\documentclass[final]{IEEEtran}
\ifCLASSINFOpdf
\else
\fi

\usepackage[ruled,linesnumbered,vlined]{algorithm2e}
\SetKw{KwBy}{by}
\usepackage{amsthm,amssymb,graphicx,multirow,amsmath,bm,color,amsfonts}
\usepackage[update,prepend]{epstopdf}
\usepackage{cite}
\usepackage{tabulary}
\usepackage{tikz}
\usetikzlibrary{positioning,fit,arrows.meta,calc}
\usepackage{bbm} 
\usepackage{multirow}
\usepackage{comment}
\usepackage[caption=false]{subfig}
\usepackage[normalem]{ulem}

\makeatletter
\newcommand{\nosemic}{\renewcommand{\@endalgocfline}{\relax}}
\newcommand{\dosemic}{\renewcommand{\@endalgocfline}{\algocf@endline}}
\let\oldnl\nl
\newcommand{\nonl}{\renewcommand{\nl}{\let\nl\oldnl}}
\usepackage{makecell}

\usepackage{optidef}

\newcommand{\tran}{^{\mathsf{T}}}                 
\newcommand{\herm}{^{\mathsf{H}}}                 
\newcommand{\E}{\mathbb{E}}                       
\newcommand{\CN}{\mathcal{CN}}                    
\renewcommand{\Re}{\operatorname{Re}}             
\renewcommand{\Im}{\operatorname{Im}}             
\newcommand{\funcsty}[1]{\operatorname{\FuncSty{#1}}}
\newcommand{\softmax}{\funcsty{softmax}}          
\newcommand{\MultiHead}{\funcsty{MultiHead}}      
\newcommand{\Concat}{\funcsty{Concat}}            
\newcommand{\FFN}{\funcsty{FFN}}                  
\newcommand{\round}{\funcsty{round}}              
\newcommand{\sg}{\funcsty{sg}}                    
\newcommand{\ReLU}{\funcsty{ReLU}} 

\DeclareMathOperator*{\argminA}{arg\,min}
\DeclareMathOperator*{\argmaxA}{arg\,max}

\def\nb0{{\bf{0}}}
\def\nb1{{\bf{1}}}

\def\E{\mathbb{E}}

\allowdisplaybreaks 
\begin{document}
\pagenumbering{gobble}
\graphicspath{{./figures/}}
\title{
	Task-Oriented Feedback and 3GPP Codebook-Based Precoding for FDD Multi-User MIMO
}
\author{
	Yongqiang Zhang, \IEEEmembership{Member,~IEEE,} and Qurrat-Ul-Ain Nadeem, \IEEEmembership{Senior Member,~IEEE}
	\thanks{Yongqiang Zhang and Qurrat-Ul-Ain Nadeem are with the Engineering Division, New York University Abu Dhabi (NYUAD), Abu Dhabi, UAE.
		Qurrat-Ul-Ain Nadeem is also with the Research Institute NYUAD Wireless Center, Abu Dhabi, UAE, and the NYU Tandon School of Engineering, Brooklyn, NY 11201, USA.
		(e-mails: \{yz12825, qurrat.nadeem\}@nyu.edu)}
}

\maketitle
\thispagestyle{empty}
\pagestyle{empty}

\begin{abstract}
	In frequency-division duplexing (FDD) multi-user multiple-input multiple-output (MIMO) downlink systems, channel state information (CSI) acquisition relies on downlink CSI-reference signal (CSI-RS) transmission and finite-rate user equipment (UE) feedback.
	The 3rd Generation Partnership Project (3GPP) specifies Type I and Type II codebooks to enable structured finite-rate CSI feedback.
	In this paper, rather than explicitly reconstructing the channels at the BS, we investigate a task-oriented approach in which the limited UE feedback is optimized directly for the subsequent multi-user precoding decision.
	Specifically, we jointly design the CSI-RS, distributed feedback policies at the UEs, and a codebook-constrained multi-user precoding policy at the BS to maximize the downlink sum rate.
	Each UE maps its received CSI-RS observations to finite-rate feedback using a neural network followed by finite scalar quantization (FSQ), while the BS jointly maps the feedback from all UEs to transmit precoding directions drawn from the 3GPP Type I or Type II codebook. We refer to the resulting framework as end-to-end codebook-based precoding (eCoPrec), whose components are jointly trained under the sum-rate maximization objective.
	Numerical results demonstrate that eCoPrec outperforms learning-based baselines under the same CSI-RS overhead and feedback payload, despite constraining the final data precoding directions to the Type I/II codebooks.
\end{abstract}

\section{Introduction}

Multi-user multiple-input multiple-output (MIMO) precoding allows a base station (BS) to serve several users on the same time-frequency resources, and its performance critically depends on the downlink channel state information (CSI) available at the BS~\cite{Dreifuerst2023a,Jin2023, Zhang2026}.
In time-division duplexing (TDD) systems, the BS can acquire this information from uplink pilots by exploiting channel reciprocity. In frequency-division duplexing (FDD) systems, however, uplink and downlink operate over different frequency bands, and downlink CSI must therefore be acquired through downlink reference-signal transmission and finite-rate feedback from the user equipments (UEs). Classical limited-feedback analysis shows that the feedback payload per UE must scale with both the number of BS antennas and the signal-to-noise ratio (SNR) to maintain a bounded rate loss relative to perfect-CSI precoding~\cite{Jindal2006}.
While extensive research has addressed this overhead through compressed CSI feedback~\cite{Wen2018,Sohrabi2021,Carpi2025}, fifth-generation New Radio (5G NR) supports implicit CSI reporting based on standardized codebooks~\cite{Chen2022, Ning2026, Ziao2025}. 
Rather than feeding back the channel coefficients themselves, the UE reports a precoding matrix indicator (PMI), providing the BS with a structured finite-rate representation of the preferred spatial transmission characteristics.

The Type I and Type II codebooks specified by the 3rd Generation Partnership Project (3GPP) provide structured codebook-based representations for PMI reporting~\cite{Ning2026,Ziao2025,TS38214}.
Both exploit spatially oversampled discrete Fourier transform (DFT) beams, but provide different tradeoffs between feedback overhead and spatial resolution.
Type I codebooks provide a relatively compact representation of preferred spatial transmission directions, whereas Type II codebooks combine multiple spatial beams with quantized amplitude and phase coefficients to provide higher-resolution CSI, particularly for multi-user MIMO operation.
Based on the channel information obtained from its CSI-RS measurements, the UE selects the Type I or Type II codebook parameters used to form the PMI report. We refer to this use of the codebook for conveying finite-rate CSI from the UE to the BS as \emph{codebook-based CSI feedback}.
Importantly, such feedback does not require the final multi-user data precoder to coincide with the reported codeword.
The BS may instead use the reported information to reconstruct an effective channel for each UE and subsequently compute an unconstrained multi-user precoder, such as zero-forcing (ZF) or regularized ZF (RZF)~\cite{Fu2023,Dreifuerst2024b}.
For example, \cite{Dreifuerst2024b} reconstructs channel information from Type II feedback and subsequently employs RZF for multi-user data transmission.

A different use of a finite codebook is to constrain the precoding matrix or directions actually applied for downlink data transmission to a predefined set. We refer to this mode of operation as \emph{codebook-based precoding}.
In such an architecture, the UE still provides finite-rate information to support the precoding decision, which may take the form of a conventional PMI or another limited-rate report, while the BS selects the data precoder from the prescribed codebook based on the available UE feedback. This mode of operation is relevant to practical implementations in which precoding is realized through a finite set of candidate matrices or beams.
In the OpenAirInterface implementation of 5G NR, for example, the UE reports a Type I PMI and the corresponding codeword is used for downlink data precoding~\cite{Bui2025}. 
In the commercial grade NVIDIA Aerial platform, the applied precoding matrix is confined to a preconfigured set of candidate matrices, whose index is signaled by the scheduler to the physical layer over the internal interface~\cite{Aerial2025}.
Industry white papers describe the same operation mode for massive MIMO systems, in which the BS transmits using beamformers from the standardized codebook~\cite{Ericsson2025,Samsung2020}.
Beyond cellular systems, transmit beamforming based on finite codebooks has long been used in wireless local area networks (WLANs)~\cite{Gu2013}. 
Having distinguished between codebook-based CSI feedback and codebook-based precoding, we next review recent advances in these two directions.

\subsection{Related Work}

Codebook-based designs have received considerable attention in the MIMO literature. 
The studies most relevant to this work can be broadly grouped according to the role played by the codebook: (i) codebook-based CSI feedback, where the finite-rate UE report provides the BS with a structured representation of the downlink channel~\cite{Jindal2006,Yoo2007,Chen2022,Sang2024,Ma2023,Dreifuerst2024b}, and (ii) codebook-based precoding, where the precoder applied for data transmission is itself constrained to a finite codebook~\cite{Dai2012,Thoota2019,Maleki2024,Xu2022b, Li2026b}.

In codebook-based CSI feedback, the codebook serves as a quantization alphabet for the report, and the BS recovers the downlink CSI of each UE from the received report that is then used to design the precoder. 
In~\cite{Jindal2006}, each UE quantizes its channel direction using a codebook, and the reported index provides the BS with a directional estimate of the corresponding channel. 
The authors in~\cite{Yoo2007} further allow each UE to report a scalar channel-quality value together with the quantized direction, which the BS uses to select the served UEs. 
A deep learning-based implicit feedback scheme was proposed in~\cite{Chen2022} to improve the  accuracy of the reconstructed CSI at the BS, in which a neural encoder-decoder pair replaces the codebook search at the UE and the codebook lookup at the BS. 
For the multi-user downlink, the authors in~\cite{Sang2024} replace the coefficient quantization of the Type II codebook with a learned compressor, while the BS reconstructs the CSI of each UE from the compressed report. 
The design in~\cite{Ma2023} retains the standardized Type II report and trains BS-side networks for port selection and CSI reconstruction in a multi-user system.
In~\cite{Dreifuerst2024b}, machine learning is used to design codebooks for initial access and Type II feedback, from which the BS reconstructs the channels of multiple UEs. These approaches retain an intermediate CSI-recovery stage: the finite-rate codebook-based UE report is first converted into channel or channel-related information at the BS, which is then used to determine the multi-user data precoder.

In codebook-based precoding, by contrast, the precoder applied for data transmission is constrained to a finite codebook.
A codebook-indicator feedback scheme for Long Term Evolution-Advanced (LTE-A) was designed in~\cite{Dai2012}, where the precoder of each UE is constructed from two indicated codebook matrices and the UEs are paired for multi-user transmission through additional companion indicators. 
Multi-user sum-rate maximization under codebook-constrained precoding was addressed in~\cite{Thoota2019} through minorization-maximization algorithms that jointly select codebook columns and allocate transmission power based on channel estimates fed back by the UEs.
The codebook in~\cite{Thoota2019}, however, is unstructured and consists of unit-norm beamforming vectors drawn uniformly from the complex unit sphere. The authors in~\cite{Maleki2024} considered the single-user case with a precoder constrained to the Type I codebook and developed low-complexity indicator-selection algorithms. 
A neural network was trained in~\cite{Xu2022b} to predict the preferred codeword of each UE under partial uplink-downlink reciprocity, thereby avoiding exhaustive codebook search. 
The authors in~\cite{Li2026b} studied codebook-constrained precoder selection based on deep learning under TDD operation for near-field extremely large-scale MIMO, where the UEs transmit uplink pilots and the BS exploits channel reciprocity to select the precoder for data transmission from a predefined DFT codebook. 
In these designs, however, the codebook-based precoder selection is not jointly optimized with the finite-rate UE feedback.

The above studies therefore leave a gap between the two lines of research. Existing codebook-based CSI feedback methods primarily use the finite-rate report to recover channel-related information before precoder computation, whereas existing codebook-based precoding methods generally assume that the information required for precoder selection is already available or design the precoder-selection stage separately from the finite-rate UE feedback process. To the best of our knowledge, no prior work has jointly designed the downlink CSI-RS, distributed finite-rate UE feedback under Type I/II feedback-bit budgets, and BS-side multi-user precoder selection while constraining the resulting precoding directions to the 3GPP Type I or Type II codebook structures.
This constitutes an important problem as we will explain next, and will be the focus of this work. 

\subsection{Contribution}

Based on the above observations, we investigate the joint design of the CSI-RS transmission, finite-rate UE feedback, and codebook-constrained multi-user precoding for maximizing the downlink sum rate in FDD systems.
We refer to this framework as end-to-end codebook-based precoding (eCoPrec).
Unlike approaches that use the limited feedback primarily to reconstruct the individual UE channels, the eCoPrec framework treats the feedback as a task-oriented representation: the UE reports are optimized directly for the eventual multi-user precoding decision, and the BS jointly interprets the reports from all UEs to account for inter-user interference without explicitly reconstructing their channels.

We deliberately constrain the resulting precoding directions to the 3GPP Type I and Type II codebook structures rather than allowing unrestricted continuous-domain precoding. This choice provides a structured finite precoding alphabet for direct BS-side selection from the learned UE reports, thereby avoiding the need for an intermediate CSI-reconstruction stage. Moreover, retaining the standardized codebook structures allows us to isolate the gains achieved by task-oriented feedback and joint multi-user precoder selection from those that could arise from redesigning or learning a new precoding codebook. The resulting formulation therefore asks whether the available finite feedback budget can be used directly for the ultimate multi-user precoding task while retaining a practically relevant, standardized codebook structure.

The eCoPrec optimization problem is challenging because it involves discrete decisions at both the UE and BS sides. Each UE must map its local noisy CSI-RS observation to a finite-bit report, while the BS must jointly map the reports from all UEs to Type I- or Type II-constrained precoding directions and their transmission powers.
We address these coupled discrete and continuous design variables using a deep learning framework.
The main contributions are summarized as follows:
\begin{itemize}
	\item
	We formulate the eCoPrec problem for the multi-user FDD downlink, jointly optimizing the CSI-RS matrix, a common feedback policy independently executed by each UE using only its local noisy CSI-RS observation, and a BS-side precoding policy that jointly selects the precoding directions of all UEs from the 3GPP Type I or Type II codebook and determines their transmission powers.
	Unlike conventional 3GPP Type I/II PMI feedback, the finite-bit UE reports are not required to encode a Type I/II PMI or explicitly represent the individual UE channels.
	Instead, the feedback policy is learned directly for multi-user sum-rate maximization, with the report payload constrained to match the feedback-bit budget of the 3GPP Type I or Type II PMI configurations.
	\item 
	We convert the eCoPrec problem into an end-to-end learning task and integrate the CSI-RS matrix, the shared UE feedback policy, and the BS-side precoder-selection policy within a unified neural architecture.
	The CSI-RS matrix is incorporated as a trainable layer, while the feedback policy consists of a common neural encoder followed by finite scalar quantization (FSQ), whose output alphabet is sized to match the feedback-bit budget of the corresponding 3GPP Type I or Type II PMI configuration.
	The precoding policy is realized by a Transformer-based network that jointly maps the finite-rate reports from all UEs to their precoding-codebook indices and transmission powers.
	The resulting architecture satisfies the Type I/Type II feedback-bit budgets and precoding-codebook constraints by construction, and all components are trained jointly to maximize the downlink sum rate.
	\item 
	Through extensive simulations for both the Type~I and Type~II codebooks, we compare the proposed eCoPrec framework with various schemes under the same CSI-RS length and feedback-bit budget.
	The baselines include a learning-based implementation of conventional codebook-based CSI feedback, where the UEs report Type I/II codebook indicators and the BS uses the resulting channel information to design continuous-domain multi-user precoders, and a learning-based finite-rate feedback scheme optimized for BS-side channel reconstruction before precoder design. 
	The proposed eCoPrec algorithm consistently achieves a higher sum rate than these learning-based schemes across a wide range of system configurations. 
	Further, it closely approaches the performance of an idealized codebook-based CSI feedback benchmark with perfect downlink CSI at the UEs and continuous-domain precoding at the BS.
\end{itemize}

The remainder of this paper is organized as follows. 
Section~\ref{sec:system_model} introduces the system and codebook models, and further outlines the proposed eCoPrec problem.
Section~\ref{sec:framework} presents the learning-based eCoPrec optimization framework and its training procedure. Section~\ref{sec:simulations} provides the simulation results and design insights. 
Finally, Section~\ref{sec:conclusion} concludes this paper.

\subsection{Notation}
Boldface lowercase letters (e.g., $\mathbf{h}$) denote column vectors, boldface uppercase letters (e.g., $\mathbf{H}$) denote matrices, and calligraphic letters (e.g., $\mathcal{K}$) denote sets or maps. 
The operators $(\cdot)\tran$ and $(\cdot)\herm$ denote the transpose and the conjugate transpose, respectively. $\mathbb{R}$ and $\mathbb{C}$ denote the real and complex fields, $j=\sqrt{-1}$ is the imaginary unit, and $\mathbf{I}_N$ is the $N\times N$ identity matrix. 
The notations $\|\cdot\|_2$ and $\|\cdot\|_{\mathrm F}$ denote the Euclidean norm and the Frobenius norm, $|\cdot|$ denotes the modulus of a scalar or the cardinality of a set, $\lfloor\cdot\rfloor$ and $\lceil\cdot\rceil$ are the floor and ceiling functions, $\mathcal{O}(\cdot)$ denotes the order of computational complexity, and $\E[\cdot]$ denotes expectation. $\CN(\mathbf{\bar{m}},\mathbf{R})$ denotes the circularly symmetric complex Gaussian distribution with mean $\mathbf{\bar{m}}$ and covariance matrix $\mathbf{R}$, and $\Re(\cdot)$ and $\Im(\cdot)$ extract the real and imaginary parts of their argument.
The main notation used throughout this paper is summarized in Table~\ref{tab:notation}.

\begin{table}[t]
	\centering
	\caption{Summary of Main Notation}
	\label{tab:notation}
	\renewcommand{\arraystretch}{1.15}
	\footnotesize
	\begin{tabular}{|c|l|}
		\hline 
		\textbf{Notation} & \textbf{Description} \\
		\hline 
		$M$ & Number of BS antennas \\
		\hline
		$K$, $\mathcal{K}$ & Number and index set of the UEs \\
		\hline
		$\mathbf{h}_k$ & Downlink channel of UE $k$ \\
		\hline
		$L_{\mathrm p}$ & Number of channel propagation paths \\
		\hline
		$O$ & Oversampling factor of the DFT beams \\
		\hline
		$r$, $n$ & Group index and beam index \\
		\hline
		$\mathbf{g}_{n,r}$ & Beam steering vector $n$ of group $r$ \\
		\hline
		$L$ & Number of beams in a Type II precoder \\
		\hline
		$N_{\mathrm{PSK}}$ & Size of the phase-quantization alphabet \\
		\hline
		$\chi$ & \makecell[l]{Codebook type index: $\chi=\mathrm{I}$ and $\chi=\mathrm{II}$ refer\\ to the 3GPP Type I and Type II codebooks} \\
		\hline
		$\mathcal{Q}_\chi$ & Indicator set of codebook $\chi$ \\
		\hline
		$\mathcal{C}_\chi$ & Type $\chi$ precoding codebook \\
		\hline
		$\mathbf{q}$ & Codebook indicator of a precoder \\
		\hline
		$\mathbf{c}_\chi(\mathbf{q})$ & Precoder specified by indicator $\mathbf{q}$ \\
		\hline
		$B_\chi$ & Feedback payload of codebook $\chi$ in bits \\
		\hline
		$\tilde{\mathbf{X}}$, $T$ & \makecell[l]{CSI-RS matrix and CSI-RS length: the BS broadcasts\\ $\tilde{\mathbf{X}}\in\mathbb{C}^{M\times T}$ over $T$ symbol durations} \\
		\hline
		$P$ & Transmit power budget \\
		\hline
		$\mathcal{F}$ & Shared feedback policy of the UEs \\
		\hline
		$\mathbf{u}_k$, $\mathbf{U}$ & \makecell[l]{$B_\chi$-bit report of UE $k$, $\mathbf{U}=[\mathbf{u}_1\tran,\ldots,\mathbf{u}_K\tran]\tran$ is\\ the aggregate feedback from the $K$ UEs} \\
		\hline
		$\mathcal{G}$ & Precoding policy at the BS \\
		\hline
		$\mathbf{v}_k$ & Precoder of UE $k$ \\
		\hline
		$f_{\bm{\theta}}$ & UE-side neural encoder \\
		\hline
		$\bm{\Omega}$ & \makecell[l]{Set of all trainable parameters, $\bm{\Omega}=\{\bm{\Xi},\bm{\theta},\bm{\phi}\}$;\\ $\bm{\Xi}$, $\bm{\theta}$, and $\bm{\phi}$ parameterize the CSI-RS matrix,\\ the UE encoder, and the BS network, respectively} \\
		\hline  
	\end{tabular}
\end{table}

\section{System Model}\label{sec:system_model}

In this section, we introduce the considered multi-user FDD downlink system and the 3GPP Type I and Type II codebook models, and then formulate the eCoPrec problem.

\subsection{Channel Model}
We consider an FDD multi-user MIMO downlink transmission system.
A BS equipped with a uniform linear array (ULA) of $M$ antenna elements serves $K$ single-antenna UEs, indexed by $\mathcal{K}\triangleq\{1,\ldots,K\}$. 
The downlink channel to UE $k\in\mathcal{K}$ is $\mathbf{h}_k\in\mathbb{C}^{M\times 1}$.
Although the proposed framework does not rely on a specific channel model, our simulations adopt a sparse multipath model that is representative of millimeter wave (mmWave) propagation, in which the number of dominant scatterers is limited~\cite{Pi2011}. Accordingly, the channel of UE $k$ is modeled as the superposition of $L_{\mathrm p}$ propagation paths~\cite{Ayach2014}:
\begin{equation}\label{eq:channel_model}
	\mathbf{h}_k = \frac{1}{\sqrt{L_{\mathrm p}}} \sum_{i=1}^{L_{\mathrm p}} \alpha_{i,k}\, \mathbf{a}_{\rm t}(\psi_{i,k}),
\end{equation}
where $\alpha_{i,k}$ is the complex gain of the $i$-th path between the BS and UE $k$, $\psi_{i,k}$ is the corresponding angle of departure (AoD), and $\mathbf{a}_{\rm t}(\cdot)$ is the transmit array response vector. 
For a ULA with $M$ elements and inter-element spacing $d_{\mathrm a}$, the array response vector is
\begin{equation}\label{eq:array_response}
	\mathbf{a}_{\rm t}(\psi) = \left[1,\, e^{j\frac{2\pi}{\lambda} d_{\mathrm a} \sin\psi},\, \ldots,\, e^{j\frac{2\pi}{\lambda} d_{\mathrm a} (M-1)\sin\psi}\right]\tran,
\end{equation}
where $\lambda$ denotes the carrier wavelength.

\subsection{Codebook Model}\label{subsec:codebook}

We next describe the structure of the 3GPP Type I and Type II codebooks and characterize their associated feedback payloads, i.e., the number of bits required when the UE feedback is encoded as a Type I or Type II PMI, respectively.\footnote{In the proposed framework, these payloads are used to constrain the number of bits in the UE feedback reports. The reports themselves will be learned and are not required to follow the conventional Type I or Type II PMI format, as will be explained in subsequent sections.}

The 3GPP Type I and Type II codebooks are both generated from a common set of spatially oversampled DFT beam steering vectors~\cite{Ziao2025, Ning2026}. 
For the ULA of $M$ antenna elements considered in this paper and an oversampling factor $O$, this set is defined by two indices. 
The group index $r\in \{0,1,\ldots,O-1\}$ selects one of the $O$ orthogonal groups, and the beam index $n\in \{0,1,\ldots,M-1\}$ selects one of the $M$ beam steering vectors inside the selected group. 
In particular, the beam steering vector specified by the indicator pair $(n,r)$ is given by
\begin{equation}\label{eq:1d_beam}
	\mathbf{g}_{n,r}= \left[1,e^{j2\pi\frac{On+r}{OM}},\dots, e^{j2\pi\frac{(On+r)(M-1)}{OM}}\right]\tran \in \mathbb{C}^{M\times 1}.
\end{equation}

For the single-stream ULA setting considered in this work, a Type I codebook entry is represented by a single DFT beam-steering vector. 
Accordingly, an index $b\in\{0,1,\ldots,OM-1\}$ identifies one beam steering vector from the set of DFT beams.
The corresponding beam and group indices are obtained as $n_b=\left\lfloor\frac{b}{O}\right\rfloor$ and $r_b=b-On_b$,  respectively. 
The Type I codeword associated with index $b$ is then expressed as
\begin{equation}\label{eq:type-I-precoder}
	\mathbf{c}_{\mathrm{I}}(b) =  \mathbf{g}_{n_b,r_b}.
\end{equation}

The Type II codebook extends the precoder from a single beam to a linear combination of $L$ distinct beam steering vectors drawn from a common orthogonal group. 
The $L$ beams therefore share one group index and are addressed by $L$ distinct beam indices.
We denote the shared group index by $\tilde{r}$ and the $i$-th beam index by $\tilde{n}_i$, such that the corresponding beam steering vector is $\mathbf{g}_{\tilde{n}_i,\tilde{r}}$.
Each selected beam is further assigned a quantized amplitude weight and a quantized phase weight.
In 3GPP Type II codebooks, the amplitude weight can contain both wideband and subband-dependent
components~\cite{Ziao2025,Ning2026}. 
In this work, we consider only the wideband amplitude components and omit subband-dependent refinements. 
Specifically, the amplitude weight of the $i$-th selected beam
is quantized using a three-bit indicator $\kappa_i^{(\mathrm{a})}\in\{0,1,\ldots,7\}$.
The amplitude value $\zeta_\kappa$ associated with a generic indicator value $\kappa$ is
\begin{equation}\label{eq:wb-amp}
	\zeta_\kappa =
	\begin{cases}
		0, & \kappa=0,\\[4pt]
		\left(\frac{1}{\sqrt{2}}\right)^{7-\kappa},
		& \kappa\in\{1,\ldots,7\},
	\end{cases}
\end{equation}
and the amplitude weight of the $i$-th beam is $a_i=\zeta_{\kappa_i^{(\mathrm{a})}}$.

The phase coefficient associated with each selected beam is independently quantized over an $N_{\mathrm{PSK}}$-point alphabet.
Let $\kappa_i^{(\mathrm{p})}\in \{0,1,\dots,N_{\mathrm{PSK}}-1\}$ denote the phase indicator associated with the $i$-th beam.
The corresponding phase weight is
\begin{equation}\label{eq:phase}
	\varphi_i =
	e^{j2\pi\kappa_i^{(\mathrm{p})}/N_{\mathrm{PSK}}},
	\qquad i=1,\ldots,L,
\end{equation}
where $N_{\mathrm{PSK}}$ determines the phase-quantization resolution.

Under the Type II codebook model considered in this work, for a given indicator set $ (\tilde{r},
\{\tilde{n}_i\}_{i=1}^{L},
\{\kappa_i^{(\mathrm{a})}\}_{i=1}^{L},
\{\kappa_i^{(\mathrm{p})}\}_{i=1}^{L}) $, the corresponding Type II codeword is therefore expressed  as
\begin{equation}\label{eq:type-II-precoder}
	\mathbf{c}_{\mathrm{II}}
	\left(
	\tilde{r},
	\{\tilde{n}_i\}_{i=1}^{L},
	\{\kappa_i^{(\mathrm{a})}\}_{i=1}^{L},
	\{\kappa_i^{(\mathrm{p})}\}_{i=1}^{L}
	\right)
	=
	\sum_{i=1}^{L}
	a_i\varphi_i\,\mathbf{g}_{\tilde{n}_i,\tilde{r}}.
\end{equation}

For notational compactness in the subsequent analysis, let $\chi\in\{\mathrm{I},\mathrm{II}\}$ denote the codebook type.
For UE $k$, let $\mathbf{q}_k\in\mathcal{Q}_{\chi}$ represent the codebook indicators that specify its codeword, where $\mathcal{Q}_{\chi}$ is the admissible indicator set for codebook type $\chi$. 
Specifically,
\begin{equation}\label{eq:unified-codebook-indicator}
	\mathbf{q}_k =
	\begin{cases}
		b_k, & \chi=\mathrm{I},\\[3pt]
		\left(
		\tilde{r}_k,
		\{\tilde{n}_{k,i}\}_{i=1}^{L},
		\{\kappa_{k,i}^{(\mathrm{a})}\}_{i=1}^{L},
		\{\kappa_{k,i}^{(\mathrm{p})}\}_{i=1}^{L}
		\right), & \chi=\mathrm{II}.
	\end{cases}
\end{equation}

For a given indicator $\mathbf{q}_k$, 
$\mathbf{c}_{\chi}(\mathbf{q}_k)$ denotes the corresponding Type $\chi$ codeword, as defined in~\eqref{eq:type-I-precoder} for $\chi=\mathrm{I}$ and~\eqref{eq:type-II-precoder} for $\chi=\mathrm{II}$.
The Type $\chi$ codebook is therefore
\begin{equation}\label{eq:codebook-set}
	\mathcal{C}_{\chi}
	=
	\left\{
	\mathbf{c}_{\chi}(\mathbf{q}) :
	\mathbf{q}\in\mathcal{Q}_{\chi}
	\right\}.
\end{equation}

In conventional Type I/II PMI-based CSI feedback, the UE selects the codebook parameters based on the channel information obtained from its CSI-RS measurements and reports the corresponding indicators to the BS. 
The reported indicators provide the BS with a codebook-based representation of the UE's spatial channel characteristics, which may subsequently be used for channel reconstruction and multi-user precoder design.
In the proposed framework, by contrast, the Type I/II codewords defined above constitute the allowable downlink data precoding directions, while the UE feedback and BS-side codeword-selection policies are jointly designed as formulated in Section~\ref{subsec:prob_formu}.

To enable a fair comparison with conventional Type I/II PMI feedback, we constrain the learned UE reports in our framework to the same feedback payload as the corresponding PMI configuration. We therefore first characterize the number of bits required to represent the Type I and Type II PMI reports defined above~\cite{Ning2026}. 
Denoting these bit requirements by $B_{\mathrm{I}}$ and $B_{\mathrm{II}}$, respectively, we have
\begin{equation}\label{eq:type-I-feedback-bits}
	B_{\mathrm{I}}
	=
	\left\lceil\log_2(OM)\right\rceil,
\end{equation}
and
\begin{equation}\label{eq:type-II-feedback-bits}
	B_{\mathrm{II}}
	=
	\left\lceil\log_2 O\right\rceil
	+
	\left\lceil\log_2\binom{M}{L}\right\rceil
	+
	3L
	+
	L\log_2 N_{\mathrm{PSK}},
\end{equation}
where $\left\lceil\log_2\binom{M}{L}\right\rceil$ denotes the number of bits needed to select the $L$ distinct beams within the selected group.

\subsection{Problem Formulation}\label{subsec:prob_formu}

Based on the channel and codebook models introduced above, we now formulate the considered limited-feedback codebook-based precoding problem.
Each downlink frame consists of a CSI acquisition phase followed by a data transmission phase.
During the CSI acquisition phase, the BS transmits downlink reference signals that allow each UE to acquire an observation of its local channel and generate a finite-rate feedback report for subsequent precoder selection at the BS.
Specifically, the BS broadcasts a CSI-RS matrix $\tilde{\mathbf{X}}=[\tilde{\mathbf{x}}_1,\ldots,\tilde{\mathbf{x}}_T]\in\mathbb{C}^{M\times T}$ over $T$ symbol durations.
The corresponding observation at UE $k$ is
\begin{equation}\label{eq:CSI-RS}
	\tilde{\mathbf{y}}_k\herm
	=
	\mathbf{h}_k\herm\tilde{\mathbf{X}}
	+
	\tilde{\bm{\eta}}_k\herm
	\in
	\mathbb{C}^{1\times T},
\end{equation}
where
$\tilde{\bm{\eta}}_k\sim\CN(\mathbf{0},\sigma^2\mathbf{I}_T)$ is additive white Gaussian noise (AWGN).
In this work, we consider that the CSI-RS length satisfies $T<M$. 
Thus, \eqref{eq:CSI-RS} provides UE $k$ with a compressed noisy observation of its downlink channel.

Each UE has to send a finite-bit feedback report to the BS based solely on its local noisy CSI-RS observation.
For practical deployment purposes, we consider a common feedback policy shared by all UEs rather than a UE-specific design.
To ensure the same feedback overhead as the corresponding conventional Type I/II PMI configuration considered in Section~\ref{subsec:codebook}, the report payload is constrained to $B_\chi$ bits~\cite{Ning2026,Ziao2025}.
Let $\mathcal{F}:\mathbb{C}^{T\times 1}\to\{0,1\}^{B_\chi}$ denote the shared feedback scheme of all UEs.
The feedback generated by UE $k$ is given by
\begin{equation}\label{eq:feedback_map}
	\mathbf{u}_k
	=
	\mathcal{F}\big(\tilde{\mathbf{y}}_k\big)
	\in
	\{0,1\}^{B_\chi},
	\qquad
	\chi\in\{\mathrm{I},\mathrm{II}\}.
\end{equation}

The BS jointly exploits the reports from all UEs to determine the precoders used for downlink data transmission.
Let $\mathbf{U} = [\mathbf{u}_1\tran,\ldots,\mathbf{u}_K\tran]\tran$ denote the aggregate feedback, and let $\mathcal{G}$ denote the precoding policy at the BS.
The final downlink precoders are generated from $\mathbf{U}$ according to
\begin{equation}\label{eq:bs_map}
	\big(\mathbf{v}_1,\ldots,\mathbf{v}_K\big)
	=
	\mathcal{G}(\mathbf{U}), 
\end{equation}
in which
\begin{align}\label{eq:precoder_def}
	\mathbf{v}_k
	=
	\sqrt{\rho_k}\,
	\mathbf{c}_\chi(\widetilde{\mathbf{q}}_k),
\end{align}
where $\widetilde{\mathbf{q}}_k\in\mathcal{Q}_\chi$ denotes the indicator determined at the BS for UE $k$.
As defined in Section~\ref{subsec:codebook}, $\mathbf{c}_\chi(\widetilde{\mathbf{q}}_k)$ is the corresponding Type I or Type II codeword, which serves as the downlink data precoding direction for UE $k$, while $\rho_k\geq 0$ denotes the power allocation coefficient.
The resulting precoders must satisfy the transmit power constraint as follows
\begin{equation}\label{eq:tx_power_constraint}
	\sum_{k\in\mathcal{K}}
	\|\mathbf{v}_k\|_2^2
	=
	\sum_{k\in\mathcal{K}}
	\rho_k
	\left\|
	\mathbf{c}_\chi(\widetilde{\mathbf{q}}_k)
	\right\|_2^2
	\le P,
\end{equation}
where $P$ denotes the available transmit power budget at the BS.
Consistent with the codebook-based precoding architecture considered in this work, we deliberately restrict the data precoding directions to the Type I or Type II codebooks rather than allowing arbitrary continuous-domain precoders.
This provides a structured, standardized precoding alphabet that can be selected directly from the learned UE reports without requiring an intermediate channel-reconstruction stage.
It also allows us to isolate the gains from jointly optimizing CSI acquisition, task-oriented feedback, and multi-user codeword selection from those arising from redesigning the underlying precoding codebook.

During the data transmission phase, let $\mathbf{s}=[s_1,\ldots,s_K]\tran$ denote the transmitted symbol vector with
$\E[\mathbf{s}\mathbf{s}\herm]=\mathbf{I}_K$, where $s_k$ carries the data intended for UE $k$.
Using the precoders determined by \eqref{eq:bs_map}, the BS transmits
$\mathbf{x}=\sum_{k=1}^{K}\mathbf{v}_k s_k$.
The received signal at UE $k$ is
\begin{equation}\label{eq:rec_signal}
	y_k
	=
	\mathbf{h}_k\herm\mathbf{v}_k s_k
	+
	\sum_{k'\neq k}
	\mathbf{h}_k\herm\mathbf{v}_{k'}s_{k'}
	+
	\eta_k,
\end{equation}
where $\eta_k\sim\CN(0,\sigma^2)$ is AWGN.
Treating the signals intended for the other UEs as interference, the signal-to-interference-plus-noise ratio (SINR) of UE $k$ is
\begin{equation}\label{eq:sinr}
	\gamma_k
	=
	\frac{
		\left|\mathbf{h}_k\herm\mathbf{v}_k\right|^2
	}{
		\displaystyle
		\sum_{{k'}\neq k}
		\left|\mathbf{h}_k\herm\mathbf{v}_{k'}\right|^2
		+
		\sigma^2
	},
\end{equation}
and the corresponding achievable rate in bits/s/Hz is
\begin{equation}\label{eq:miso_rate}
	R_k
	=
	\log_2(1+\gamma_k).
\end{equation}

We are now ready to formulate the eCoPrec problem, where our objective is to jointly design the CSI-RS matrix $\tilde{\mathbf{X}}$, the UE feedback policy $\mathcal{F}$, and the precoding policy $\mathcal{G}$ at the BS to maximize the downlink sum rate. 
The feedback policy $\mathcal{F}$ is shared by all UEs and is executed in a distributed manner.
For a given codebook type $\chi\in\{\mathrm{I},\mathrm{II}\}$, the eCoPrec problem is formulated as
\begin{subequations}\label{eq:sum_rate_problem}
	\begin{align}
		\max_{\tilde{\mathbf{X}},\,\mathcal{F},\,\mathcal{G}}
		\quad
		& \sum_{k\in\mathcal{K}}
		\log_2\!\left(1+\gamma_k\right)
		\label{eq:sr_obj}\\
		\mathrm{s.t.}\quad
		& \eqref{eq:feedback_map},~
		\eqref{eq:bs_map},~
		\eqref{eq:tx_power_constraint}, \notag\\
		& \|\tilde{\mathbf{x}}_t\|_2^2
		\leq P,
		\quad t=1,\ldots,T,
		\label{eq:sr_c1}
	\end{align}
\end{subequations}
where  constraint~\eqref{eq:sr_c1} ensures that the transmit power of each CSI-RS symbol cannot exceed the power budget $P$ at the BS.

The eCoPrec problem in~\eqref{eq:sum_rate_problem} presents two main challenges. 
First, it is a highly nonconvex mixed discrete-continuous functional optimization problem, since the design variables include the feedback policy $\mathcal{F}$ and the precoding policy $\mathcal{G}$, while the latter involves discrete codebook indicators $\widetilde{\mathbf{q}}_k\in\mathcal{Q}_\chi$ and continuous power allocation coefficients $\rho_k$.
Second, the end-to-end feedback and precoding design has a distributed information structure in which each UE generates its finite-bit report $\mathbf{u}_k$ solely from its local noisy CSI-RS observation $\tilde{\mathbf{y}}_k$, whereas the BS jointly exploits the aggregate feedback $\mathbf{U}$ to determine the multi-user precoding indicators. 
These challenges make direct optimization of the eCoPrec problem analytically intractable and motivate the machine learning-based design developed in the next section.

\section{Proposed Framework}\label{sec:framework}

\begin{figure*}[!t]
	\centering
	\includegraphics[width=\textwidth]{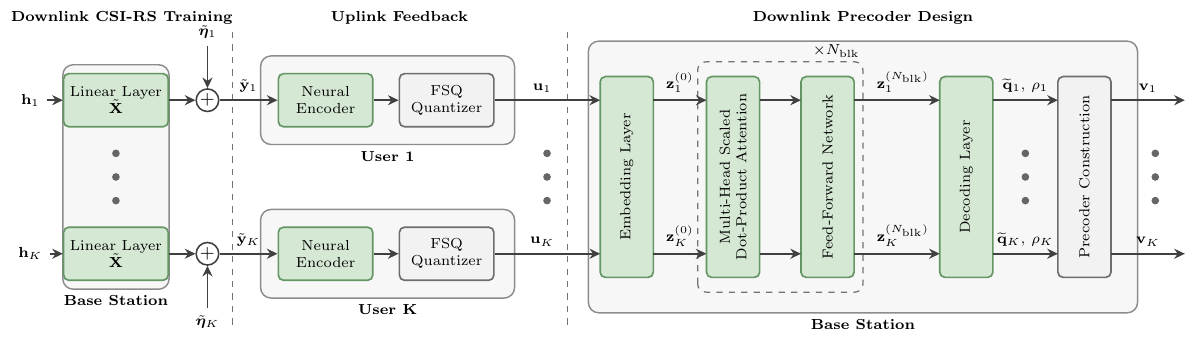}
	\caption{Block diagram of the proposed eCoPrec architecture. The CSI-RS matrix $\tilde{\mathbf{X}}$ acts as a trainable linear layer at the BS, and UE $k$ compresses its noisy observation $\tilde{\mathbf{y}}_k$ into the $B_\chi$-bit report $\mathbf{u}_k$ through the shared neural encoder and the FSQ quantizer. The downlink precoder design at the BS operates on the collected reports of the $K$ UEs. The embedding layer maps each report to the feature $\mathbf{z}_k^{(0)}$, and $N_{\mathrm{blk}}$ Transformer blocks refine the $K$ features jointly. The decoding layer then returns the 3GPP codebook indicator $\widetilde{\mathbf{q}}_k$ and the power allocation coefficient $\rho_k$ of every UE, from which the precoder construction stage builds the precoder $\mathbf{v}_k$.}
	\label{fig:framework}
\end{figure*}

Rather than directly solve the eCoPrec problem in~\eqref{eq:sum_rate_problem} through conventional numerical optimization-based methods, we integrate its three design components within a unified end-to-end learning architecture, as illustrated in Fig.~\ref{fig:framework}. 
The CSI-RS matrix $\tilde{\mathbf{X}}$, the common UE feedback policy $\mathcal{F}$, and the BS precoding policy $\mathcal{G}$ are represented by jointly trainable components that implement the complete signal processing path from downlink CSI acquisition to finite-rate user feedback and multi-user precoding. 
The resulting architecture is trained according to the sum rate objective in~\eqref{eq:sr_obj}, with the negative sum rate used as the training loss, so that the CSI-RS design, UE feedback, and codebook-based precoding are optimized jointly for the same optimization objective. 
Here, end-to-end refers to the complete processing chain from the noisy CSI-RS observations at the UEs to the final downlink precoders at the BS. 
After training, the learned CSI-RS matrix and neural network parameters are fixed, and the proposed framework maps the noisy CSI-RS observations generated by each instantaneous channel realization to the corresponding finite-bit reports and final codebook-based precoders without explicit channel reconstruction.

\subsection{Learnable CSI-RS Matrix Design}\label{subsec:csirs}

We begin with the CSI-RS transmission stage of the proposed framework.
Let $\bm{\Xi}=[\bm{\xi}_1,\ldots,\bm{\xi}_T]\in\mathbb{C}^{M\times T}$ denote the learnable parameters associated with the CSI-RS matrix
$\tilde{\mathbf{X}}$, where its real and imaginary parts are represented by separate real-valued parameters.
As specified in~\eqref{eq:CSI-RS}, the BS broadcasts the CSI-RS matrix $\tilde{\mathbf{X}}$, from which UE $k$ obtains the noisy observation
$\tilde{\mathbf{y}}_k$ through its downlink channel. 
In this context,  the noisy CSI-RS observed by a typical UE can be regarded as the multiplication of the downlink channel by $\tilde{\mathbf{X}}$, followed by additive noise.
During training, this multiplication is represented by a zero-bias linear layer whose weights are specified by $\tilde{\mathbf{X}}$, and the AWGN term
is subsequently added according to~\eqref{eq:CSI-RS}.
The corresponding complex-valued multiplication is implemented through its real and imaginary components.
This representation incorporates the CSI-RS matrix directly into the end-to-end trainable architecture without altering the physical CSI-RS
transmission model.

To ensure the per-symbol power constraint in~\eqref{eq:sr_c1},  the $t$-th CSI-RS vector is parameterized as
\begin{equation}\label{eq:csirs_reparam}
	\tilde{\mathbf{x}}_t
	=
	\sqrt{P}\,
	\frac{\bm{\xi}_t}{\|\bm{\xi}_t\|_2},
	\qquad
	t=1,\ldots,T,
\end{equation}
which ensures $\|\tilde{\mathbf{x}}_t\|_2^2=P$ for every nonzero $\bm{\xi}_t$.
Since the normalization in~\eqref{eq:csirs_reparam} is differentiable, the end-to-end training loss can update $\bm{\Xi}$ together with the subsequent feedback and precoding modules.
Consequently, the CSI-RS matrix is learned according to its contribution to the final multi-user sum rate rather than according to a separate channel estimation-oriented objective.

\subsection{Learnable Feedback Policy}\label{subsec:fsq}

After obtaining its noisy CSI-RS observation $\tilde{\mathbf{y}}_k$, UE $k$ must compress the locally available information into a $B_\chi$-bit report that is useful for the subsequent multi-user precoding decision at the BS.
We therefore parameterize the common feedback policy $\mathcal{F}$ by a neural network followed by the FSQ operation~\cite{Mentzer2023}. 
Let  
$\bar{\mathbf{y}}_k
=
\big[
\Re(\tilde{\mathbf{y}}_k)\tran,
\Im(\tilde{\mathbf{y}}_k)\tran
\big]\tran
\in\mathbb{R}^{2T}$
denote the real-valued representation of the CSI-RS observation at user $k$, and let $f_{\bm{\theta}}:\mathbb{R}^{2T}\rightarrow\mathbb{R}^{d}$
denote the common UE-side neural network with trainable parameters $\bm{\theta}$.
The network maps $\bar{\mathbf{y}}_k$ to the continuous representation $\mathbf{w}_k=f_{\bm{\theta}}(\bar{\mathbf{y}}_k)\in\mathbb{R}^{d}$.

To convert $\mathbf{w}_k$ into a finite-bit representation, FSQ assigns $J_i\geq2$ uniformly spaced quantization levels to latent dimension $i\in\{1,\ldots,d\}$.
The corresponding level index is
\begin{align}\label{eq:fsq_quant}
	\nu_{k,i}
	=
	\round\!\left(
	\frac{J_i-1}{2}
	\left[\tanh(w_{k,i})+1\right]
	\right),
\end{align}
where $\round(\cdot)$ represents rounding to the nearest integer, $\tanh(\cdot)$ denotes the hyperbolic tangent function, which bounds the input to the scalar quantizer, and $\nu_{k,i}\in\{0,\ldots,J_i-1\}$ specifies the selected quantization level.
The corresponding quantized value is $\hat{w}_{k,i}=-1+2\nu_{k,i}/(J_i-1)$.
Hence, the quantized latent vector $\hat{\mathbf{w}}_k=[\hat{w}_{k,1},\ldots,\hat{w}_{k,d}]\tran$ can take at most $\prod_{i=1}^{d}J_i$ distinct values.

The number of latent dimensions $d$ and the level counts $\{J_i\}_{i=1}^{d}$ are selected before training to satisfy $\prod_{i=1}^{d}J_i \leq 2^{B_\chi}$, which guarantees that every FSQ index tuple can be represented within the prescribed $B_\chi$-bit feedback budget. 
Let $\bm{\nu}_k=[\nu_{k,1},\ldots,\nu_{k,d}]\tran$ collect the quantization-level indices of UE $k$, and let $\mathcal{E}_\chi$ denote a fixed one-to-one binary encoding of the admissible index tuples.
The feedback report is then constructed as
\begin{equation}\label{eq:fsq_feedback}
	\mathbf{u}_k
	=
	\mathcal{E}_\chi(\bm{\nu}_k)
	\in
	\{0,1\}^{B_\chi}.
\end{equation}

Ultimately, this feedback policy $\mathcal{F}$  learns a task-oriented compression of the local CSI-RS observation whose finite output alphabet remains consistent with the feedback budget of the Type I or Type II codebook.
This enables the BS to jointly exploit the reports from all UEs for determining the final codebook-based precoders.

\subsection{Learnable Precoding Policy}\label{subsec:prec}

The finite-bit reports produced by the feedback policy must be jointly interpreted at the BS to coordinate the precoding decisions across UEs.
This subsection specifies the precoding policy $\mathcal{G}$ in~\eqref{eq:bs_map}, which maps the aggregate feedback $\mathbf{U}$ to the codebook indicators $\{\widetilde{\mathbf{q}}_k\}$ and the power allocation coefficients $\{\rho_k\}$ required by~\eqref{eq:precoder_def}.
We parameterize the learnable part of $\mathcal{G}$ by a Transformer architecture with trainable parameter set $\bm{\phi}$, since its attention mechanism can extract features that capture the hidden relations among the UEs.

The BS first inverts the fixed encoding $\mathcal{E}_{\chi}$ in~\eqref{eq:fsq_feedback} to recover the quantized latent vector $\hat{\mathbf{w}}_k$ from each report $\mathbf{u}_k$.
A shared linear embedding layer maps each recovered representation to the initial UE feature
$\mathbf{z}_k^{(0)}
=
\mathbf{W}_{\mathrm E}\hat{\mathbf{w}}_k
+
\mathbf{b}_{\mathrm E}
\in\mathbb{R}^{D}$,
where $\mathbf{W}_{\mathrm E}\in\mathbb{R}^{D\times d}$ and $\mathbf{b}_{\mathrm E}\in\mathbb{R}^{D}$ are the embedding weight matrix and bias vector, and $D$ denotes the feature dimension of the network at the BS.
The features of the $K$ UEs are collected as $\mathbf{Z}^{(0)} = [\mathbf{z}_1^{(0)},\ldots,\mathbf{z}_K^{(0)}]\tran$.
The subsequent feature refinement must respect two properties of the multi-user precoding task.
First, the refined feature of UE $k$ must depend on the reports of all UEs, because the precoders jointly determine the inter-user interference in~\eqref{eq:sinr}.
Second, the UE indices are arbitrary labels, so a permutation of the $K$ reports must permute the $K$ precoders accordingly and must not alter their values.
Multi-head scaled dot-product attention provides both properties.
It couples all $K$ features through pairwise attention weights and is permutation equivariant with respect to the UE ordering.
The features are therefore refined by $N_{\mathrm{blk}}$ Transformer blocks, each of which consists of multi-head attention followed by a position-wise feed-forward network (FFN).
For a generic feature matrix $\mathbf{Z} = [\mathbf{z}_1,\ldots,\mathbf{z}_K]\tran
\in\mathbb{R}^{K\times D}$, these two operations are 
\begin{equation}\label{eq:multihead}
	\MultiHead(\mathbf{Z})
	=
	\Concat\!\left(
	\mathbf{A}_1,\ldots,\mathbf{A}_{N_{\mathrm A}}
	\right)
	\mathbf{W}_{\mathrm{MH}},
\end{equation}
and
\begin{equation}\label{eq:ffn}
	\FFN(\mathbf{z}_k)
	=
	\mathbf{W}_{\mathrm F,2}
	\ReLU\!\left(
	\mathbf{W}_{\mathrm F,1}\mathbf{z}_k
	+
	\mathbf{b}_{\mathrm F,1}
	\right)
	+
	\mathbf{b}_{\mathrm F,2}, \forall 1\leq k \leq K,
\end{equation}
where $\Concat(\cdot)$ denotes the concatenation of the $N_{\mathrm A}$ head outputs along the feature dimension, $\mathbf{W}_{\mathrm{MH}}\in\mathbb{R}^{D\times D}$ is the trainable projection matrix that combines the concatenated attention-head outputs, $\ReLU(\cdot)$ applies the rectified linear unit $\max(0,\cdot)$ to each entry of its input argument, and $\mathbf{W}_{\mathrm F,1}$, $\mathbf{W}_{\mathrm F,2}$, $\mathbf{b}_{\mathrm F,1}$, and $\mathbf{b}_{\mathrm F,2}$ are the weight matrices and bias vectors of the FFN.
The matrix $\mathbf{A}_{\ell}$ is the scaled dot-product attention of head $\ell$, which is computed as
\begin{equation}\label{eq:attention_head}
	\mathbf{A}_{\ell}
	=
	\softmax\!\left(
	\frac{\mathbf{Z}\mathbf{W}_{\ell}^{\mathrm Q}
		\left(\mathbf{Z}\mathbf{W}_{\ell}^{\mathrm K}\right)\tran}
	{\sqrt{d_{\mathrm A}}}
	\right)
	\mathbf{Z}\mathbf{W}_{\ell}^{\mathrm V},
\end{equation}
where $\mathbf{W}_{\ell}^{\mathrm Q}$, $\mathbf{W}_{\ell}^{\mathrm K}$, and $\mathbf{W}_{\ell}^{\mathrm V}$ are the query, key, and value projections of head $\ell$, respectively, and $d_{\mathrm A}=D/N_{\mathrm A}$ is the dimension of each attention head.
The operator $\softmax(\cdot)$ acts on each row of its matrix argument and maps a row of scaled query-key scores $\bm{\delta}=[\delta_1,\ldots,\delta_K]$ to the attention weights $e^{\delta_i}/\sum_{i'=1}^{K}e^{\delta_{i'}}$, $i=1,\ldots,K$, which are nonnegative and sum to one.

After the $N_{\rm blk}$ Transformer blocks, let $\mathbf{z}_k^{(N_{\rm blk})}\in\mathbb{R}^D$ denote the extracted feature for UE $k$.
A shared linear decoding layer converts this feature to the real and imaginary components of a continuous-domain soft precoder according to
\begin{equation}\label{eq:soft_precoder}
	\mathbf{v}_k^{\mathrm{soft}}
	=
	\mathbf{o}_{k,1:M}
	+
	j\mathbf{o}_{k,M+1:2M}
	\in
	\mathbb{C}^{M\times1},
\end{equation}
in which
\[
\mathbf{o}_k
=
\mathbf{W}_{\mathrm v}
\mathbf{z}_k^{(N_{\rm blk})}
+
\mathbf{b}_{\mathrm v}
\in
\mathbb{R}^{2M},
\]
where $\mathbf{o}_{k,1:M}$ and $\mathbf{o}_{k,M+1:2M}$ contain the first $M$ and last $M$ entries of $\mathbf{o}_k$, respectively.
The same parameters $\mathbf{W}_{\mathrm v}$ and $\mathbf{b}_{\mathrm v}$ are used for every UE.

The soft precoder is converted to the indicators of the configured codebook through its correlations
$\beta_{k,n,r}
\triangleq
\mathbf{g}_{n,r}\herm\mathbf{v}_k^{\mathrm{soft}}$
with the beam steering vectors in~\eqref{eq:1d_beam}.
For the Type I codebook, the beam indicator is selected as
\begin{equation}\label{eq:type1_projection}
	\tilde{b}_k
	=
	\argmaxA_{b\in\{0,1,\ldots,OM-1\}}
	\left|
	\beta_{k,n_b,r_b}
	\right|^2,
\end{equation}
where $(n_b,r_b)$ is the beam and group index pair associated with $b$ according to Section~\ref{subsec:codebook}.

For the Type II codebook, the indicator in~\eqref{eq:unified-codebook-indicator} consists of the shared group index, the $L$ beam indices, and one amplitude and one phase indicator for each selected beam.
For a given $\mathbf{v}_k^{\mathrm{soft}}$, the group index and the beam indices are jointly selected as
\begin{equation}\label{eq:type2_support}
	\left(
	\tilde{r}_k,
	\{\tilde{n}_{k,i}\}_{i=1}^{L}
	\right)
	=
	\argmaxA_{r,\,n_1,\ldots,n_L}
	\sum_{i=1}^{L}
	\left|
	\beta_{k,n_i,r}
	\right|^2,
\end{equation}
where the maximization is over the group index $r\in\{0,\ldots,O-1\}$ and the beam indices $0\leq n_1<\cdots<n_L\leq M-1$.
The ordering restricts the selection to $L$ distinct beams and is imposed without loss of generality.

The phase and amplitude indicators of each selected beam can be expressed respectively as
\begin{equation}\label{eq:type2_phase}
	\kappa_{k,i}^{(\mathrm p)}
	=
	\argminA_{\kappa\in
		\{0,1,\ldots,N_{\mathrm{PSK}}-1\}}
	\left|
	\tilde{\beta}_{k,i}
	-
	\left|
	\tilde{\beta}_{k,i}
	\right|
	e^{j2\pi\kappa/N_{\mathrm{PSK}}}
	\right|^2,
\end{equation}
and
\begin{equation}\label{eq:type2_amp}
	\kappa_{k,i}^{(\mathrm a)}
	=
	\argminA_{\kappa\in\{0,1,\ldots,7\}}
	\left|
	\zeta_\kappa
	-
	\frac{
		\left|
		\tilde{\beta}_{k,i}
		\right|
	}{
		\displaystyle
		\max_{1\leq i'\leq L}
		\left|
		\tilde{\beta}_{k,i'}
		\right|
	}
	\right|^2,
\end{equation}
where $i=1,\ldots,L$, $\tilde{\beta}_{k,i} = \beta_{k,\tilde{n}_{k,i},\tilde{r}_k}$ denotes the correlation of the $i$-th selected beam, and $\zeta_\kappa$ is the amplitude value associated with indicator $\kappa$ according to~\eqref{eq:wb-amp}.
These selections constitute the Type II indicator $\widetilde{\mathbf{q}}_k$ in~\eqref{eq:unified-codebook-indicator}.

Once the codebook indicators have been determined, the power allocation coefficient of the $k$-th UE can be derived as follows
\begin{equation}\label{eq:power_alloc}
	\rho_k
	=
	\frac{
		P\pi_k
	}{
		\left\|
		\mathbf{c}_\chi
		(\widetilde{\mathbf{q}}_k)
		\right\|_2^2
	},
\end{equation}
where
$\pi_k
=
\|\mathbf{v}_k^{\mathrm{soft}}\|_2^2/
\sum_{k'\in\mathcal{K}}
\|\mathbf{v}_{k'}^{\mathrm{soft}}\|_2^2$.
In this context,  the transmit power constraint~\eqref{eq:tx_power_constraint} is met with equality.

From the perspective of end-to-end optimization, the FSQ rounding in~\eqref{eq:fsq_quant} and the indicator selections in~\eqref{eq:type1_projection}-\eqref{eq:type2_amp} are discrete operations that interrupt gradient backpropagation.
The next subsection therefore addresses these operations within the joint training of the CSI-RS matrix, the feedback policy, and the precoding policy.

\subsection{End-to-End Training Procedure}\label{subsec:training}

The trainable parameters of the eCoPrec framework consist of the CSI-RS parameters $\bm{\Xi}$ in~\eqref{eq:csirs_reparam}, the shared UE encoder parameters $\bm{\theta}$, and the BS network parameters $\bm{\phi}$.
We collect them in $\bm{\Omega}\triangleq\{\bm{\Xi},\bm{\theta},\bm{\phi}\}$.
By the module constructions of the previous subsections, every constraint of~\eqref{eq:sum_rate_problem} is satisfied.
The functional problem~\eqref{eq:sum_rate_problem} therefore reduces to the finite-dimensional unconstrained problem
\begin{equation}\label{eq:train_problem}
	\max_{\bm{\Omega}}\ \ \E\left[\sum_{k\in\mathcal{K}}\log_2\!\big(1+\gamma_k(\bm{\Omega})\big)\right],
\end{equation}
where $\gamma_k(\bm{\Omega})$ denotes the SINR in~\eqref{eq:sinr} induced by the eCoPrec framework, and the expectation is taken over the channels $\{\mathbf{h}_k\}_{k\in\mathcal{K}}$ and the CSI-RS noise $\{\tilde{\bm{\eta}}_k\}_{k\in\mathcal{K}}$ as in~\eqref{eq:sr_obj}.

At each learning iteration, the expectation is approximated by the empirical average over a mini-batch of $N_{\mathrm{batch}}$ independently drawn channel and noise realizations, and the negative empirical sum rate serves as the training loss
\begin{equation}\label{eq:train_loss}
	\mathcal{L}(\bm{\Omega}) = -\frac{1}{N_{\mathrm{batch}}}\sum_{n'=1}^{N_{\mathrm{batch}}}\sum_{k\in\mathcal{K}} \log_2\big(1+\gamma_k^{(n')}(\bm{\Omega})\big),
\end{equation}
where $\gamma_k^{(n')}(\bm{\Omega})$ is the SINR of UE $k$ under the $n'$-th realization.
The parameters are updated with a stochastic gradient descent-based approach according to~\eqref{eq:train_loss}.

Minimizing~\eqref{eq:train_loss} by backpropagation requires the gradient to traverse the complete processing chain, whereas the FSQ rounding in~\eqref{eq:fsq_quant} and the indicator selections in~\eqref{eq:type1_projection}-\eqref{eq:type2_amp} have zero gradient almost everywhere.
We handle every such operation with the stop-gradient operator $\sg(\cdot)$, which returns its argument in the forward pass and is treated as a constant in the backward pass~\cite{Mentzer2023}.
Each discrete quantity $\tau$ with a differentiable surrogate $\tilde{\tau}$ is propagated as $\tilde{\tau}+\sg(\tau-\tilde{\tau})$, so the forward pass applies the exact discrete value while the gradient follows the surrogate.
The surrogate for the FSQ rounding is the bounded quantizer input, and the surrogates for the indicator selections are continuous relaxations of the corresponding discrete selections.
The overall training procedure is summarized in Algorithm~\ref{alg:training}.
For a single channel realization, the dominant operations are the attention blocks.
In each Transformer block, the query, key, and value projections and the FFN act on the $K$ features of dimension $D$ with complexity $\mathcal{O}(KD^2)$, while the pairwise query-key products and the weighted combination of the values couple all $K$ features with complexity $\mathcal{O}(K^2D)$.
The $N_{\mathrm{blk}}$ blocks therefore incur a per-realization complexity of $\mathcal{O}(N_{\mathrm{blk}}(K^2D+KD^2))$.
Each training iteration processes a mini-batch of $N_{\mathrm{batch}}$ realizations, and the per-iteration complexity is $\mathcal{O}(N_{\mathrm{batch}}N_{\mathrm{blk}}(K^2D+KD^2))$.

\begin{algorithm}[h]
	\caption{Proposed eCoPrec Framework}\label{alg:training}
	\KwIn{Codebook type $\chi$ with feedback budget $B_\chi$, transmit power budget $P$, batch size $N_{\mathrm{batch}}$, number of epochs $N_{\mathrm{ep}}$, number of learning steps for each epoch $N_{\mathrm{it}}$, learning rate $\mu$}
	\KwOut{Trained parameters $\bm{\Omega}=\{\bm{\Xi},\bm{\theta},\bm{\phi}\}$}
	\For{$e=1$ \KwTo $N_{\mathrm{ep}}$}{
		\For{$i=1$ \KwTo $N_{\mathrm{it}}$}{
			Draw a mini-batch of $N_{\mathrm{batch}}$ realizations of $\{\mathbf{h}_k\}$ and $\{\tilde{\bm{\eta}}_k\}$\;
			Form $\tilde{\mathbf{X}}$ via~\eqref{eq:csirs_reparam} and compute $\tilde{\mathbf{y}}_k$ via~\eqref{eq:CSI-RS} for all $k$\;
			Compute $\mathbf{w}_k=f_{\bm{\theta}}(\bar{\mathbf{y}}_k)$ and form the report $\mathbf{u}_k$ via~\eqref{eq:fsq_quant}-\eqref{eq:fsq_feedback} for all $k$\;
			Determine $\widetilde{\mathbf{q}}_k$ via~\eqref{eq:type1_projection} or~\eqref{eq:type2_support}-\eqref{eq:type2_amp} and $\rho_k$ via~\eqref{eq:power_alloc} for all $k$\;
			Update $\bm{\Omega}$ according to~\eqref{eq:train_loss} with learning rate $\mu$\;
		}
	}
\end{algorithm}

\section{Numerical Results}\label{sec:simulations}

In this section, we will study the performance of our proposed eCoPrec framework using results from simulations.

\subsection{Simulation Setup and Baseline Schemes}
The carrier frequency is set to $28$~GHz, which corresponds to a wavelength of approximately $\lambda=10.7$~mm, and the BS employs a half-wavelength-spaced ULA with $d_{\mathrm a}=\lambda/2$.

Unless otherwise specified, the BS is equipped with $M=16$ antennas and serves $K=4$ UEs, each with $L_{\mathrm p}=2$ propagation paths. 
The path AoDs $\psi_{i,k}$ are independently drawn from a uniform distribution over $[-40^\circ,40^\circ]$, while the corresponding complex path gains $\alpha_{i,k}$ are independently drawn from $\CN(0,1)$. 
The CSI-RS duration is set to $T=6$, the total downlink transmit-power budget is normalized to $P=1$, and the nominal SNR is set to $10$~dB, where $\mathrm{SNR}=10\log_{10}(P/\sigma^2)$.

The oversampling factor is set to $O=4$ for both the Type I and Type II codebooks. 
For the Type II codebook, we set the number of selected beams to $L=2$ and $N_{\mathrm{PSK}}=4$. According to \eqref{eq:type-I-feedback-bits} and \eqref{eq:type-II-feedback-bits}, these configurations yield per-UE feedback budgets of $B_{\mathrm I}=6$ bits for Type I codebook and $B_{\mathrm{II}}=19$ bits for Type II codebook.

For the proposed eCoPrec framework, the UE-side network is a fully connected network with three hidden layers of $256$, $128$, and $64$ neurons.
In the FSQ module, the number of quantization levels $J_i$ is limited to $J_i\leq 4$ for each latent dimension, while the values of $J_i$  and the number of latent dimensions $d$  are jointly chosen to meet the corresponding feedback-bit budget.
The precoding network at the BS employs $N_{\mathrm{blk}}=2$ Transformer blocks, each with $N_{\mathrm A}=4$ attention heads, a feature dimension of $D=172$, and an FFN hidden dimension of $264$.
The proposed eCoPrec framework is trained using the Adam optimizer~\cite{Kingma2015} with a learning rate of $\mu=2\times10^{-4}$, a mini-batch size of $N_{\mathrm{batch}}=1024$, $N_{\mathrm{it}}=20$ mini-batch updates per epoch, and $N_{\mathrm{ep}}=3000$ epochs, corresponding to approximately $6.14\times10^{7}$ channel realizations in total.
The validation performance is evaluated over a fixed set of $10^4$ independently generated channel realizations.
All simulation results reported in this section are collected on a mobile workstation with an Intel Core i9-14900HX CPU, an NVIDIA RTX 3500 Ada Laptop GPU, and $64$~GB of DDR5 memory, with all schemes implemented in PyTorch $2.4.1$ under Python $3.11$.

We compare eCoPrec with three baseline schemes designed to evaluate the benefits of task-oriented UE feedback, joint multi-user optimization, and codebook-constrained precoding. 
The latter two baselines operate under the same CSI-RS length and per-UE feedback budget as the proposed eCoPrec framework.
\begin{itemize}
	\item 
	\emph{Perfect CSI feedback with RZF precoding} ({\bf PCSI-RZF}): Each UE is assumed to know its downlink channel perfectly and reports the codebook indicator that maximizes its own beamforming gain, i.e., $\mathbf{q}_k=\argmaxA_{\mathbf{q}\in\mathcal{Q}_{\chi}}|\mathbf{h}_k\herm\mathbf{c}_{\chi}(\mathbf{q})|^2$. 
	The selected codeword is reported to the BS and used as a quantized representation of the UE's channel direction. 
	The BS collects these directions in  $\hat{\mathbf{H}}_{\chi}=\left[\mathbf{c}_{\chi}(\mathbf{q}_1),\ldots,\mathbf{c}_{\chi}(\mathbf{q}_K)\right]\in\mathbb{C}^{M\times K}$, and performs RZF precoding under the power budget $P$ as $\mathbf{V}^{\mathrm{RZF}}=[\mathbf{v}_1,\ldots,\mathbf{v}_K]=\varsigma_{\mathrm{RZF}}\left(\hat{\mathbf{H}}_{\chi}\hat{\mathbf{H}}_{\chi}\herm+\frac{K\sigma^{2}}{P}\mathbf{I}_M\right)^{-1}\hat{\mathbf{H}}_{\chi}$, where $\varsigma_{\mathrm{RZF}}>0$ is chosen such that $\|\mathbf{V}^{\mathrm{RZF}}\|_{\mathrm F}^2=P$.
	This baseline represents codebook-based CSI feedback, where the Type I/II codebooks are used to encode the PMI reported by each UE, while the BS subsequently employs continuous-domain RZF precoding based on the reported spatial information. Since the codebook indicators are selected using perfect downlink CSI at the UEs, rather than the noisy and lower-dimensional CSI-RS observations in \eqref{eq:CSI-RS}, this baseline provides an idealized upper benchmark for the codebook-based CSI feedback architecture. Moreover, the use of continuous-domain RZF at the BS removes the Type I/II codebook constraint imposed on the data precoding directions in eCoPrec, making this a particularly important benchmark against which to evaluate the proposed codebook-based precoding framework.
	\item 
	\emph{Learned CSI feedback with RZF precoding} ({\bf LF-RZF}):
	This baseline represents a learned implementation of the codebook-based CSI feedback architecture based on Type I/II PMI reporting.
	The CSI-RS matrix and a UE-side network that maps the noisy observation $\tilde{\mathbf{y}}_k$ to the  corresponding Type I/II codebook indicator $\mathbf{q}_k \in \mathcal{Q}_\chi$ are jointly trained, so that the expected beamforming gain $\E[|\mathbf{h}_k\herm\mathbf{c}_{\chi}(\mathbf{q}_k)|^2]$ of a single UE is maximized under the $B_\chi$-bit budget.
	At the BS, the reported codewords are treated as channel-direction information and used to compute the same continuous-domain RZF precoder as in PCSI-RZF. 
	Hence, this baseline learns the CSI-RS and conventional Type I/II PMI feedback for a single-UE objective, while the subsequent multi-user precoder design remains separate from the feedback optimization.
	\item 
	\emph{Learned channel estimation with ZF precoding} ({\bf LCE-ZF}): 
	We train a neural network architecture to jointly design the CSI-RS matrix, the $B_\chi$-bit feedback scheme of the UE, and the channel reconstruction function at the BS, so that the BS can recover each downlink channel as accurately as possible from the finite-bit report.
	The training minimizes the channel reconstruction mean squared error $\E[\|\hat{\mathbf{h}}_k-\mathbf{h}_k\|_2^2]$, where $\hat{\mathbf{h}}_k$ denotes the reconstructed channel of UE $k$.
	Let $\hat{\mathbf{H}}=[\hat{\mathbf{h}}_1,\ldots,\hat{\mathbf{h}}_K]\in\mathbb{C}^{M\times K}$ collect the reconstructed channels. The BS computes the ZF precoders $\mathbf{V}^{\mathrm{ZF}}=[\mathbf{v}_1,\ldots,\mathbf{v}_K]=\varsigma_{\mathrm{ZF}}\,\hat{\mathbf{H}}\left(\hat{\mathbf{H}}\herm\hat{\mathbf{H}}\right)^{-1}$, where $\varsigma_{\mathrm{ZF}}>0$ is chosen such that $\|\mathbf{V}^{\mathrm{ZF}}\|_{\mathrm F}^2=P$.
	Unlike eCoPrec algorithm, this baseline therefore optimizes the finite-rate UE feedback for individual channel-reconstruction accuracy rather than directly for the multi-user sum-rate objective, and the reconstructed CSI is subsequently used to design the data precoder separately.
\end{itemize}

\subsection{Effect of the Number of UEs}
\begin{figure}[!htb]
	\center
	\includegraphics[width=1\columnwidth]{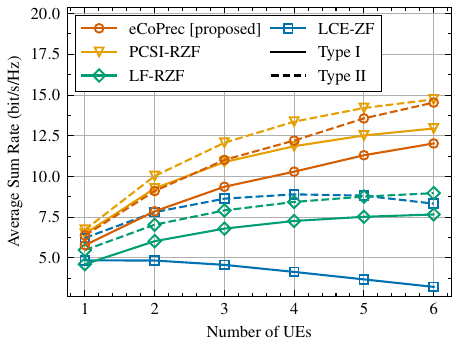}
	\caption{Average sum rate versus the number of UEs. }
	\label{fig:effK}
\end{figure}

Fig.~\ref{fig:effK} illustrates the average sum rate as a function of the number of UEs.
It is observed that the sum rates of PCSI-RZF and the proposed eCoPrec framework increase as the number of UEs increases, and the proposed eCoPrec algorithm performs close to PCSI-RZF under both codebook types.
In particular, the gap between the proposed eCoPrec framework and PCSI-RZF under the Type II codebook decreases from $9.2\%$ at $K=2$ to $1.3\%$ at $K=6$.
This result is notable because PCSI-RZF represents an idealized codebook-based CSI feedback benchmark in which each UE selects its Type II PMI using perfect downlink CSI and the BS subsequently employs unconstrained continuous-domain RZF precoding. In contrast, eCoPrec operates from the noisy and lower-dimensional CSI-RS observations in \eqref{eq:CSI-RS}, uses the same finite feedback-bit budget, and constrains the final data precoding directions to the Type II codebook. 

The two learning-based baselines, in contrast, improve more slowly with $K$, and the Type I sum rate of LCE-ZF even decreases. LF-RZF learns the CSI-RS and Type I/II PMI feedback according to a single-UE beamforming objective and subsequently applies separately designed continuous-domain RZF precoding at the BS, while LCE-ZF optimizes the finite-rate feedback for individual channel reconstruction before applying a continuous-domain ZF precoder. As more UEs are served, these intermediate single-user objectives become less well aligned with the coupled multi-user precoding task. For LCE-ZF, channel-reconstruction errors can additionally propagate into the subsequent ZF precoder and increasingly limit its interference-suppression capability.

\subsection{Effect of the Number of BS Antennas}

\begin{figure}[!htb]
	\center
	\includegraphics[width=1\columnwidth]{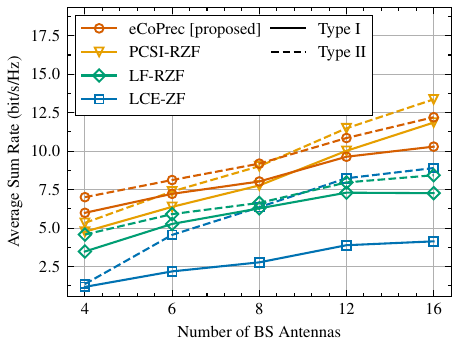}
	\caption{Average sum rate versus the number of BS antennas.}
	\label{fig:effM}
\end{figure}

In Fig.~\ref{fig:effM}, we present the average sum rate under different numbers of BS antennas.
The performance of all schemes increases as the number of BS antennas increases.
This is reasonable because a larger array provides higher beamforming gain and narrower codebook beams, which offer finer angular resolution.
It is interesting to observe that the proposed eCoPrec framework outperforms PCSI-RZF when $M\leq 8$, with the improvement at $M=4$ reaching $25.8\%$ and $31.3\%$ under the Type I and Type II codebooks, respectively.
This result is particularly noteworthy since PCSI-RZF assumes perfect CSI for PMI selection at the UEs and subsequently employs continuous-domain RZF precoding, whereas eCoPrec operates on noisy CSI-RS observations and constrains the final data precoding directions to the corresponding Type I/II codebook. 
Recall that both codebooks are constructed from the DFT beam steering vectors in~\eqref{eq:1d_beam}, and the main-lobe width of each beam is inversely proportional to the number of BS antennas.
Thus, a smaller array results in wider codebook beams and consequently coarser angular resolution.
Since each UE in PCSI-RZF selects the indicator that maximizes its own beamforming gain, without accounting for the spatial directions selected by the other UEs, different UEs may report highly overlapping wide beams when $M$ is small. 
In this case, the RZF precoder cannot effectively mitigate the inter-user interference.
In contrast, eCoPrec jointly optimizes the finite-rate UE feedback and the BS-side selection of the $K$ codewords and power-allocation coefficients for the multi-user sum-rate objective, allowing the resulting precoding directions to better account for inter-user interference.
Furthermore, LCE-ZF is the most sensitive to the array size, and its sum rate falls below $1.4$ bits/s/Hz at $M=4$, where the ZF precoder has to separate $K=4$ UEs with only four antennas, based on imperfectly reconstructed channels. 
These results demonstrate that the proposed end-to-end design is particularly beneficial when the angular resolution of the codebook is limited. 

\subsection{Effect of SNR}

\begin{figure}[!htb]
	\center
	\includegraphics[width=1\columnwidth]{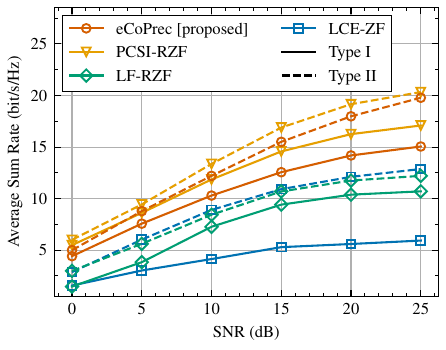}
	\caption{Average sum rate versus the SNR.}
	\label{fig:effSNR}
\end{figure}

The impact of the SNR on the average sum rate is examined in Fig.~\ref{fig:effSNR}.
We can see that the average sum rates of all schemes increase as the SNR increases.
In the high SNR regime, the sum rates of the two learning-based baselines gradually saturate, due to residual inter-user interference arising from the individually selected indicators in LF-RZF and channel reconstruction errors in LCE-ZF.
As the noise power decreases, these sources of interference become increasingly dominant and limit the achievable sum rate.
In contrast, the sum rate of the proposed eCoPrec framework keeps increasing with the SNR and achieves $97.3\%$ of that of PCSI-RZF at an SNR of $25$~dB under the Type II codebook.
Moreover, the proposed eCoPrec algorithm outperforms the better-performing learning-based baseline by at least $33\%$ at every considered SNR under both codebook types.
Therefore, we can conclude that the end-to-end training under the sum rate objective can effectively mitigate the inter-user interference over the considered SNR range.

\subsection{Effect of CSI-RS Length}

\begin{figure}[!htb]
	\center
	\includegraphics[width=1\columnwidth]{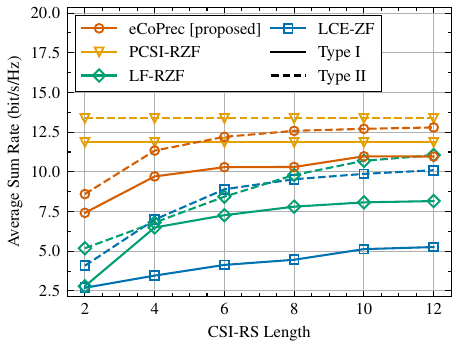}
	\caption{Average sum rate versus the CSI-RS length.}
	\label{fig:effT}
\end{figure}

Fig.~\ref{fig:effT} evaluates the effect of the CSI-RS length $T$. The performance of PCSI-RZF does not change with $T$, since it assumes perfect CSI at the UEs, while the sum rates of the three finite-feedback schemes increase as $T$ increases. The proposed eCoPrec framework consistently achieves a markedly higher sum rate than the two learning-based baselines. When $T$ increases from 6 to 12, the sum rate of eCoPrec improves by less than 7\% under both codebook types, whereas that of LF-RZF under the Type II codebook improves by more than 30\%. Despite this, eCoPrec with $T=4$ outperforms both LF-RZF and LCE-ZF even when they use $T=12$.
Furthermore, at $T=2$, where the received CSI-RS symbols provide only a low-dimensional observation of the $M=16$-dimensional channel, eCoPrec still achieves 64.3\% of the PCSI-RZF sum rate under the Type II codebook. 

The different sensitivity to $T$ reflects the different objectives used to design the finite-rate feedback. Under the same feedback-bit budget, LF-RZF and LCE-ZF optimize the UE feedback according to single-user intermediate objectives, namely conventional PMI selection and individual channel reconstruction, respectively. In contrast, eCoPrec directly optimizes the finite-rate UE reports for the subsequent multi-user precoding decision. Consequently, eCoPrec is less sensitive to reductions in the CSI-RS length and retains strong performance even with short CSI-RS observations.

\subsection{Effect of the Number of Channel Propagation Paths}

\begin{figure}[!htb]
	\center
	\includegraphics[width=1\columnwidth]{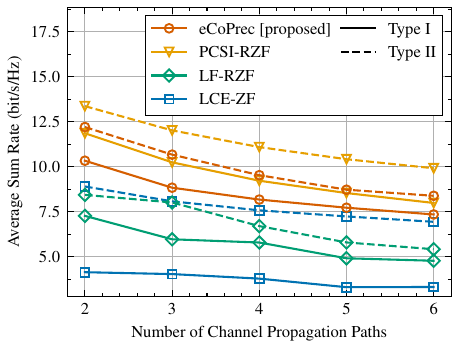}
	\caption{Average sum rate versus the number of channel propagation paths.}
	\label{fig:effLp}
\end{figure}

Fig.~\ref{fig:effLp} analyzes the impact of the number of channel propagation paths.
As expected, the performance of all schemes decreases as the number of channel propagation paths increases.
As $L_{\mathrm p}$ grows, the channel energy is distributed across a larger number of angular components, making it more difficult to represent the channel/precoder using the limited number of DFT beams available through the considered codebook structures.
For all schemes, the Type II codebook achieves a higher sum rate than the Type I codebook, since its combination of multiple beams with quantized amplitude and phase coefficients provides a richer representation of the multipath channel/precoder than the single-beam Type I structure.
For PCSI-RZF, the advantage of the Type II codebook over the Type I codebook grows from $12.7\%$ to $24.2\%$ as $L_{\mathrm p}$ increases from $2$ to $6$.
Among the schemes that operate on the noisy CSI-RS observations, the proposed eCoPrec algorithm achieves the best performance for every considered $L_{\mathrm p}$.
Under the Type I codebook, its sum-rate gains over LF-RZF and LCE-ZF are at least $41.3$\%  and  $116.2$\%, respectively, while the corresponding gains under the Type II codebook are at least $33.2$\% and $20.5$\%.

\section{Conclusion}\label{sec:conclusion}

In this paper, we investigated codebook-based precoding for multi-user FDD downlink systems, where the downlink data precoding directions are constrained to the 3GPP Type I or Type II codebook structures. We proposed the eCoPrec framework to jointly learn the CSI-RS matrix, a distributed finite-rate feedback policy at the UEs, and a codebook-constrained multi-user precoding policy at the BS for maximizing the downlink sum rate. Specifically, each UE independently maps its local noisy CSI-RS observation to a finite-bit report using a common neural encoder followed by FSQ, with the report payload constrained to match the feedback budget of the corresponding Type I/II PMI configuration. The resulting reports are task-oriented and are not required to encode conventional Type I/II PMIs or explicitly represent the individual UE channels. The BS jointly processes the reports from all UEs using a Transformer-based network to determine their Type I/II codebook-based precoding directions and transmission powers. The CSI-RS matrix, UE feedback policy, and BS precoding policy are trained jointly in an end-to-end manner under the sum-rate maximization objective, with differentiable surrogates used to handle the scalar quantization at the UE side and indicator-selection at the BS side. 

Numerical results demonstrated that the proposed eCoPrec framework consistently outperforms the learning-based baselines, which follow either codebook-based CSI feedback or limited feedback for BS-side channel reconstruction and employ continuous-domain ZF/RZF precoding.
The sum-rate gain of the proposed eCoPrec framework over these baselines grows as the number of served UEs increases and as the CSI-RS length decreases.
Moreover, the proposed eCoPrec algorithm can approach the performance of codebook-based CSI feedback with perfect downlink CSI at the UEs.
Notably, these gains are achieved despite constraining the final data precoding directions to the Type I/II codebooks instead of employing continuous domain precoding.
These results demonstrate that task-oriented joint design of CSI acquisition, finite-rate feedback, and codebook-constrained multi-user precoding can provide substantial performance gains under limited CSI acquisition and feedback resources.
 
\bibliographystyle{IEEEtran}
\bibliography{IEEEabrv,hokie-HD}
\end{document}